\documentclass[aps,prl,reprint,superscriptaddress,amsmath,amssymb,floatfix]{revtex4-2}
\usepackage{graphicx}
\usepackage{bm}
\usepackage{xcolor}

\usepackage[colorlinks=true,linkcolor=blue,citecolor=blue,urlcolor=blue]{hyperref}
\begin{document}

\title{Chiral Domain Walls as Intrinsic Ratchets}

\author{Collins Ashu Akosa}
\email{collins.akosa@gmail.com}
\affiliation{Department of Theoretical and Applied Physics, African University of Science and Technology (AUST), Km 10 Airport Road, Galadimawa, Abuja F.C.T, Nigeria}
%\affiliation{Department of Applied Physics, Waseda University, Okubo, Shinjuku-ku, Tokyo 169-8555, Japan}
\author{Rub\'en M. Otxoa de Zuazola}
\affiliation{Hitachi Cambridge Laboratory, J. J. Thomson Avenue, CB3 OHE Cambridge, United Kingdom}
\affiliation{Donostia International Physics Center, 20018 San Sebasti\'an, Spain}
\author{Kabir Salihu Suraj}
\affiliation{RIKEN Center for Emergent Matter Science, 2-1 Hirosawa, Wako 351-0198, Saitama, Japan.}
\author{Gen Tatara}
\affiliation{RIKEN Center for Emergent Matter Science, 2-1 Hirosawa, Wako 351-0198, Saitama, Japan.}
\affiliation{RIKEN Cluster for Pioneering Research (CPR), Wako, Japan.}
\author{Masahito Mochizuki}
\affiliation{Department of Applied Physics, Waseda University, Okubo, Shinjuku-ku, Tokyo 169-8555, Japan}
\date{\today}

\begin{abstract}
Directed motion under unbiased driving generally requires broken dynamical or spatial symmetries. 
Here, we demonstrate that the velocity-dependent friction of chiral magnetic domain walls turns them into intrinsic ratchets: a zero-mean biharmonic drive, which breaks only the time-shift symmetry, displaces them in a sample whose magnetic energy landscape is spatially uniform.
 A unified sum rule relates the rectification of ferromagnetic and antiferromagnetic domain walls to their nonlinear friction, revealing two distinct mechanisms. In ferromagnetic tracks where the hard-axis anisotropy favors N\'eel walls, the competition between wall breathing and chirality-dependent dissipation produces a reversal of the drift at a critical chiral damping determined, to leading order, solely by the magnetic anisotropies. In antiferromagnets, Lorentz contraction instead enhances chiral dissipation and, at fixed velocity amplitudes, amplifies the backward drift. Remarkably, under spin-transfer torque, the conventional Gilbert contribution cancels, leaving a ratchet response governed by chiral damping within our model. These predictions are quantitatively confirmed by micromagnetic simulations. Our findings establish nonlinear rectification as a probe of chiral dissipation and reveal a fundamental distinction between the dissipative dynamics of ferromagnetic and antiferromagnetic solitons.
\end{abstract}

\maketitle

%===============================================================================
Chiral N\'eel domain walls are the information carriers of racetrack memories and domain-wall
logic~\cite{Parkin2008,Allwood2005,Luo2020}. In ferromagnets they are driven by spin--orbit torques at hundreds of meters per
second~\cite{Miron2011,Emori2013,Ryu2013}, and in antiferromagnets, which have no stray field and no conventional gyrotropic Walker breakdown, at
several kilometers per second~\cite{Jungwirth2016,Baltz2018,Gomonay2016,Shiino2016}, although strong staggered fields or currents
cause Walker-like and multiple breakdowns of their own~\cite{Otxoa2020,LeeOtxoa2024,VelezOtxoa2025}. In both cases the motion is limited by how
the wall dissipates energy. The spin--orbit coupling and broken inversion symmetry that stabilize chiral walls through the
Dzyaloshinskii--Moriya interaction (DMI) also make the damping chiral: the dissipation of a twisted texture depends on its
handedness~\cite{Jue2016,Akosa2016,Freimuth2017,Akosa2018,Kim2018,Ganguly2021,Safeer2022,Akosa2024}. This chiral damping
(CD) has the symmetry of the DMI and does not enter the linear ferromagnetic resonance of a uniform state; its signatures in
spin waves have been isolated: Brillouin light scattering has resolved a linewidth that is odd in the wave vector and separates the CD of
magnons from the DMI frequency shift~\cite{Kim2024}. For moving domain walls, which are governed by the CD of the texture, the two have
so far been separated only by fitting models that contain both~\cite{Jue2016,Akosa2024}, and a signature that CD alone can
produce is still missing.

In antiferromagnets, a signature of CD is even harder to obtain. Their domain walls can be driven by the staggered N\'eel
spin--orbit (NSO) field of crystals with locally broken inversion symmetry~\cite{Zelezny2014,Gomonay2016}, by the damping-like
spin--orbit torque (SOT) of an adjacent heavy metal~\cite{Shiino2016}, by spin-transfer torques (STT)~\cite{Hals2011,Swaving2011}
or by magnons~\cite{Tveten2014,Kim2014}. Because the two sublattices precess in opposite senses, the gyrotropic coupling that
tilts a moving ferromagnetic wall vanishes, and the wall behaves instead as a relativistic soliton whose dynamics is set by
the exchange~\cite{Kim2014,Tveten2014}. Spin--orbit coupling without inversion symmetry, which makes ferromagnetic walls chiral, acts on
antiferromagnetic walls in the same way, both on their energy and on their damping, but the absence of a net magnetization, which makes
antiferromagnets attractive, also hides their dissipation, and the CD of an antiferromagnetic wall has no known signature.

It turns out that the ratchet effect in domain walls can supply this missing signature. Ratchets turn unbiased, zero-mean forces into directed motion, a principle
that powers molecular motors and has been realized in systems ranging from Josephson junctions to cold
atoms~\cite{Reimann2002,Hanggi2009}. Domain-wall ratchets, however, have so far relied on an asymmetry built into the sample,
such as asymmetric pinning landscapes~\cite{PerezJunquera2008} or engineered anisotropy profiles~\cite{Franken2012}, which
masks the response of the wall itself. In a uniform system, a ratchet can instead arise from a nonlinear response of the
moving object to a drive that breaks the shift symmetry $h(t+T/2)=-h(t)$, such as a biharmonic force~\cite{Flach2000,Chen2019}. For topological solitons,
such as the kinks of damped Klein--Gordon systems, this response comes from an internal mode, the oscillating width, which the
damping couples to translation~\cite{Salerno2002,MoralesMolina2003,MoralesMolina2006}; the drift then reads out how the
dissipation couples to the internal structure of the moving object. Biharmonic fields also rectify skyrmions in uniform films,
where the drift arises from the oscillating dissipation of the breathing skyrmion~\cite{Chen2019}.

\begin{figure*}[!tb]
\includegraphics[width=\textwidth]{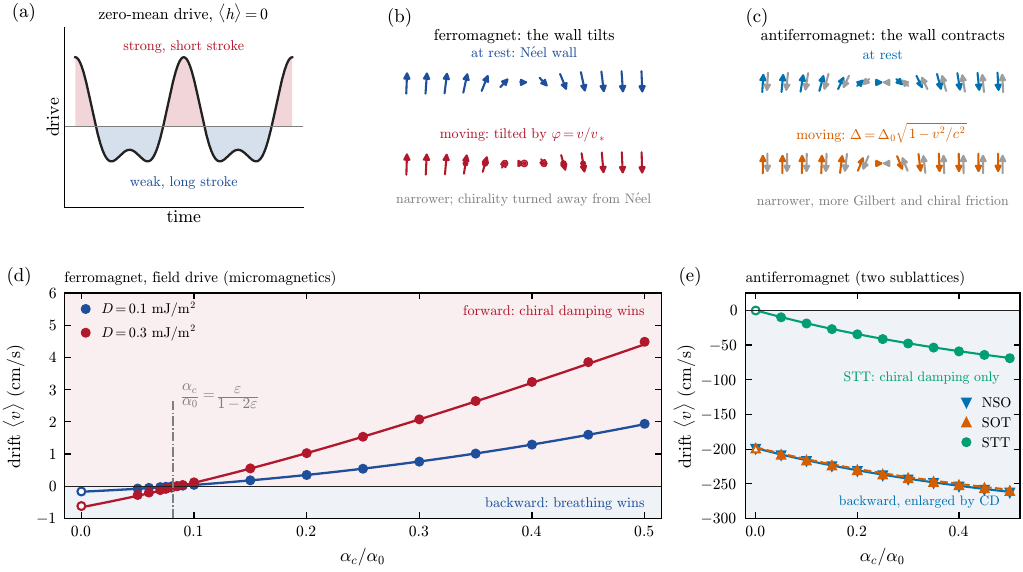}
\caption{One principle, two mechanisms. (a)~Zero-mean biharmonic drive with a short, strong forward stroke and a long, weak
backward stroke. (b)~A moving FM wall tilts away from the N\'eel configuration; the tilt narrows it, raising its friction, and turns its
chirality away from the N\'eel direction, lowering its CD. (c)~A
moving AFM wall (sublattices coloured and grey) does not tilt but is Lorentz contracted, which raises both its Gilbert and its
chiral friction. (d)~FM drift versus $\alpha_c/\alpha_0$ from micromagnetics (symbols) and theory (lines): backward without CD,
forward above $\alpha_c/\alpha_0=\varepsilon/(1-2\varepsilon)$. (e)~AFM drift from two-sublattice simulations for N\'eel spin--orbit (NSO),
spin--orbit-torque (SOT) and spin-transfer-torque (STT, $b=1/2$) drive: backward, enlarged by CD; the STT drift exists only
through CD. Open symbols: $\alpha_c=0$.}
\label{fig:concept}
\end{figure*}

In this Letter, we show that the friction of a chiral domain wall itself supplies this
nonlinearity. As the wall moves, its width changes and its internal magnetization tilts, and both changes alter how much
energy it dissipates, the chiral part included. The resulting velocity-dependent friction makes the wall a ratchet whose
asymmetry lies in its dynamics, not in an asymmetric potential: a drive with a short, strong stroke in one direction and a
long, weak one in the other displaces the wall steadily in a uniform sample (Fig.~\ref{fig:concept}). The ratchet is thus of the internal-mode type;
what is new is that its direction encodes the symmetry of the dissipation. A single sum rule
governs ferromagnetic (FM) and antiferromagnetic (AFM) walls, but the velocity enters their friction in different ways,
through the tilt in a ferromagnet and through the Lorentz contraction in an antiferromagnet, and CD acts on the two in
opposite ways.

\emph{Sum rule.}---We describe a N\'eel wall of position $q$, width $\Delta$ and in-plane tilt $\varphi$ by collective coordinates~\cite[Secs.~S1, S3 and S13]{SM}.
For both orders, the equation of motion of the position reads, with $v=s\dot q$ and $s=\pm1$ the wall type,
\begin{equation}
\frac{\alpha}{\Delta}\,v+\frac{d\mathcal G}{dt}=\gamma H ,
\label{eq:cc}
\end{equation}
where $\alpha/\Delta$ is the friction and $H$ the drive, written as an effective field that includes the efficiency of
a current-induced torque, and $\gamma$ is the gyromagnetic ratio including $\mu_0$, so that $\gamma H$ is a rate for $H$ in A/m. The middle term is a total time derivative: the gyrotropic term,
$\mathcal G=\varphi$, of a ferromagnet, and the inertia, $\mathcal G=(\rho/2S)\,v/\Delta$, of an antiferromagnet, with $\rho$ the inertia
density and $S$ the spin density of one sublattice. For a periodic drive of zero mean it averages out, and
\begin{equation}
\Big\langle\frac{\alpha}{\Delta}\,v\Big\rangle=\gamma\langle H\rangle=0 .
\label{eq:sumrule}
\end{equation}
Within the collective-coordinate description, this sum rule is exact for any waveform and amplitude for which the wall
reaches a periodic steady motion (below Walker breakdown in the FM, and below the relativistic and current-driven breakdowns in the
AFM~\cite{Otxoa2020,LeeOtxoa2024}). A drift therefore requires the
friction, or the efficiency of the drive, to depend on velocity. Writing $\alpha/\Delta=(\bar\alpha/\Delta_0)(1-Cv^2)$, with $\bar\alpha=\alpha_0+\alpha_c$ the damping of the wall at rest,
Eq.~\eqref{eq:sumrule} gives to leading order $\langle v\rangle=C\langle v^3\rangle$, where $v(t)$ is the linear response. For the
biharmonic drive $H=H_1\cos\omega t+H_2\cos(2\omega t+\psi)$, with velocity amplitudes $v_{1,2}$, at low frequency,
\begin{equation}
\langle v\rangle=\frac34\,C\,v_1^2v_2\cos\psi .
\label{eq:drift}
\end{equation}
The drift is cubic in the amplitude, vanishes for a single harmonic, which preserves the shift symmetry, and is directed along
the strong stroke for $C>0$ and against it for $C<0$. The sign of $C$ is set by the physics of the wall.

\emph{Ferromagnet.}---A moving FM wall tilts in proportion to its velocity, $\varphi=v/v_*$, with $v_*=\gamma\Delta_0(H_K+H_D)$ set by the
hard-axis and DMI fields~\cite{Schryer1974,Thiaville2012}. The tilt narrows the wall,
$\Delta=\Delta_0/(1+\varepsilon\sin^2\varphi)^{1/2}$ with $\varepsilon=K_\perp/K$, which raises its friction. The CD of the wall,
$\alpha_c(\Delta_0/\Delta)\cos\varphi$, is enhanced by the steeper gradient of the narrowed wall but reduced by the smaller projection of its
chirality onto the N\'eel direction; to second order in the tilt, it decreases as $\alpha_c[1-(1-\varepsilon)\varphi^2/2]$ for any $\varepsilon<1$.
Combining this reduction of the CD with the breathing gives~\cite[Sec.~S4]{SM},
\begin{equation}
C_{\rm FM}=\frac{\lambda}{v_*^2},\qquad \lambda=\frac{\kappa_c(1-\varepsilon)}{2}-\frac{\varepsilon}{2},
\label{eq:lambda}
\end{equation}
with $\kappa_c=\alpha_c/\bar\alpha$. Without CD, the breathing alone drives the wall backward, $\lambda=-\varepsilon/2$, and Gilbert damping with a rigid
width gives no drift at all under field drive, even though the wall tilts. The CD reverses the drift at
\begin{equation}
\frac{\alpha_c}{\alpha_0}=\frac{\varepsilon}{1-2\varepsilon}\simeq0.08\quad(\varepsilon=0.07),
\label{eq:threshold}
\end{equation}
which, to leading order for field drive, contains only the ratio of the two anisotropies. The reversal requires $\varepsilon>0$, a hard
axis that favors the N\'eel wall, as in tracks narrow enough that the edge charges of a Bloch wall make the N\'eel wall the
magnetostatic ground state, or with an in-plane crystalline anisotropy; in extended films with perpendicular anisotropy the stray field
favors Bloch walls~\cite{Thiaville2012}, $\varepsilon<0$, and $\lambda>0$ for every $\alpha_c\ge0$: the field-driven drift is then forward with and
without CD. For either sign, the CD contribution, $\partial\lambda/\partial\kappa_c=(1-\varepsilon)/2$, is forward, and the drift ratio $R$ below gives
$\kappa_c$~\cite[Sec.~S8]{SM}. The DMI sets the size of the drift, through $v_*$, the relaxation rate of the tilt
and an internal twist of the wall, but not its sign: in simulations from $D=0$ to 0.5~mJ/m$^2$, the drift is backward at every $D$
without CD and forward at every $D$ for $\alpha_c=0.2\,\alpha_0$ and $0.3\,\alpha_0$, in agreement with the twist-corrected
theory~\cite[Sec.~S11~G]{SM}.
\ Current drive adds two handles~\cite{Boulle2011,Boulle2013}. The efficiency $\cos\varphi$ of the damping-like SOT falls as the wall
tilts, which shifts $\lambda$ to $\lambda-\tfrac12<0$: the SOT ratchet is always backward, and the ratio of the SOT- and field-driven drifts
at equal velocity waveform, $R=(\lambda-\tfrac12)/\lambda$, yields $\kappa_c$ without fitting parameters. Under STT, the non-adiabatic drive and
the friction carry the same factor $1/\Delta$, the breathing drops out, and the drift,
$\langle v\rangle=\tfrac12\kappa_c(1-\varepsilon)\,b(b-1)^2s\langle u^3\rangle/v_*^2$ with $b=\beta/\bar\alpha$, vanishes without CD in the present damping model~\cite[Sec.~S7]{SM}.

\begin{figure}[!tb]
\includegraphics[width=\columnwidth]{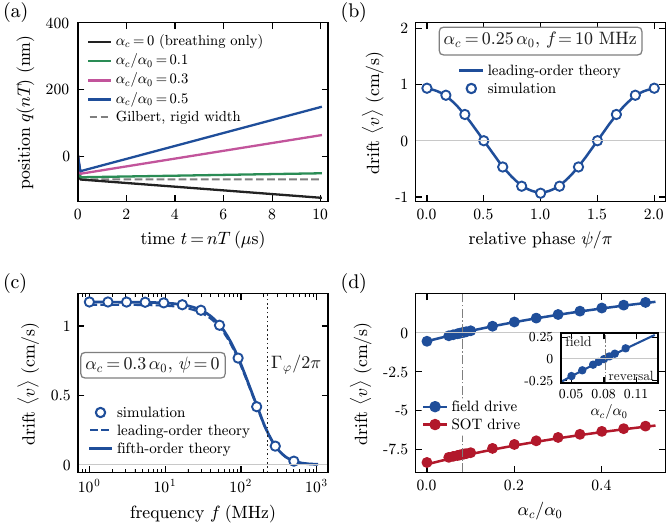}
\caption{Ferromagnet: ratchet from the collective-coordinate equations ($v_1=2v_2=50$~m/s, $\varphi_{\max}\simeq0.14$). (a)~Wall position at
10~MHz; dashed: Gilbert damping and rigid width. (b)~Phase and (c)~frequency dependence of the drift (symbols) and theory (lines;
solid in (c): with the fifth-order correction). (d)~Field and SOT drift versus $\alpha_c/\alpha_0$; the inset zooms on the reversal.}
\label{fig:fmcc}
\end{figure}

We first integrate the collective-coordinate equations with the full nonlinear tilt, width and damping, for a wall with
$\Delta_0=10$~nm and $K_\perp/K=0.07$ (Fig.~\ref{fig:fmcc}). Under a zero-mean biharmonic field the wall drifts steadily: backward without
CD, driven by the breathing alone, and forward at a rate that grows with $\alpha_c$ once the CD dominates. With Gilbert damping
and a rigid width the drift vanishes to $10^{-13}$~cm/s, as the sum rule requires~\cite[Sec.~S9]{SM}. It follows $\cos\psi$, shows a plateau below the
tilt relaxation rate, $\Gamma_\varphi/2\pi\approx220$~MHz, and reverses at $\alpha_c/\alpha_0\approx0.081$, whereas the SOT-driven drift stays
backward; for a peak tilt $\varphi_{\max}\simeq0.14$, Eq.~\eqref{eq:drift} and its SOT counterpart agree with the integration to within 2\%, and a fifth-order theory removes the remainder~\cite[Sec.~S10]{SM}.

\begin{figure}[!tb]
\includegraphics[width=\columnwidth]{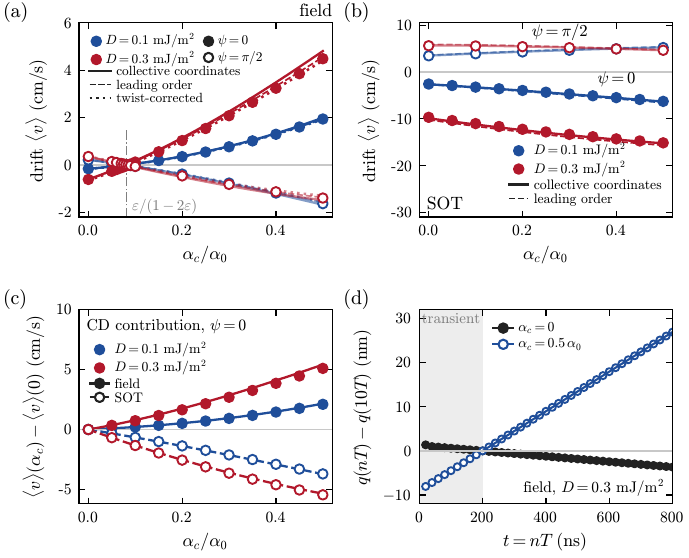}
\caption{Ferromagnet: micromagnetic ratchet (50~MHz, $\varphi_{\max}\le0.3$). (a)~Field and (b)~SOT drift versus $\alpha_c/\alpha_0$ for
$\psi=0$ (filled) and $\pi/2$ (open); lines: collective coordinates (solid), leading order (dashed), twist-corrected theory
(dotted). (c)~CD contribution, $\langle v\rangle(\alpha_c)-\langle v\rangle(0)$. (d)~Wall position without and with CD: the drift reverses.}
\label{fig:fm}
\end{figure}

Figure~\ref{fig:fm} tests these predictions with one-dimensional micromagnetic simulations of a wall with $\Delta_0=10$~nm,
$K_\perp/K=0.07$ and $\alpha_0=0.02$, driven at 50~MHz with a peak tilt $\varphi_{\max}\le0.3$~\cite[Sec.~S11]{SM}. Without CD the field-driven
drift is backward, $-0.160$ and $-0.612$~cm/s for $D=0.1$ and 0.3~mJ/m$^2$. It changes sign at $\alpha_c/\alpha_0=0.0811$ and 0.0849,
against 0.0814 from Eq.~\eqref{eq:threshold}, and grows to $+1.94$ and $+4.48$~cm/s at $\alpha_c=0.5\,\alpha_0$. Under SOT, with the same
motion of the wall, the drift stays backward for every $\alpha_c$, so that field and SOT rectify in opposite directions once
$\alpha_c>0.08\,\alpha_0$. The small remaining deviations reveal that a moving DMI wall twists internally: the DMI restoring torque
is concentrated at the wall centre, so that its tails tilt further than its centre. Including this twist analytically, without
free parameters, reproduces the field-driven drifts to within 0.6\% and 1.8\% and the reversal points to within
$3\times10^{-4}$, and the SOT-to-field ratio returns $\alpha_c/\alpha_0=-0.007$, 0.127, 0.262 and 0.537 for input values 0, 0.125, 0.25 and
0.5~\cite[Sec.~S12]{SM}. We focus on one dimension, which corresponds to the collective-coordinate model; simulations of
96-nm-wide strips, in the same local model (effective anisotropy and hard axis), show that the second dimension leaves the physics unchanged, the direction of the drift and its reversal by
CD, and affects only the size of the drift and the position of the threshold~\cite[Sec.~S11~H]{SM}. At 50~MHz the tilt lags the
drive, which leaves a drift at $\psi=\pi/2$, where the quasistatic drift vanishes, of sign opposite to that at $\psi=0$; under SOT it reaches
about $+5$~cm/s [Fig.~\ref{fig:fm}(b)]~\cite[Sec.~S8]{SM}.

\begin{figure*}[!tb]
\includegraphics[width=\textwidth]{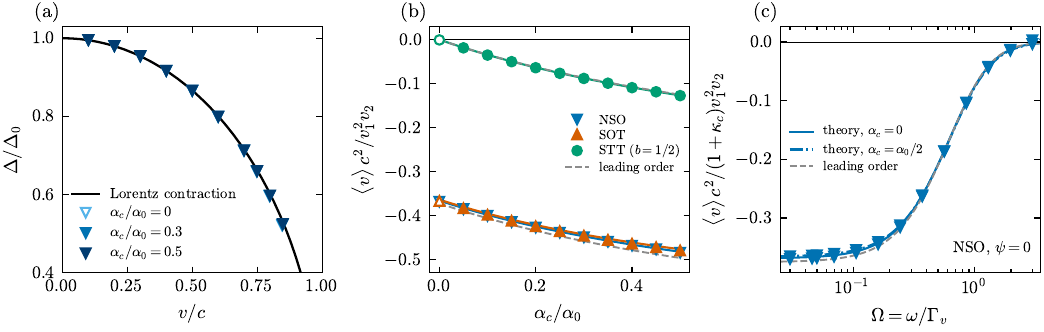}
\caption{Antiferromagnet: two-sublattice simulations (symbols; open: $\alpha_c=0$) and theory (lines). (a)~Width of the moving wall versus
its velocity and the Lorentz contraction, Eq.~\eqref{eq:lorentz}. (b)~NSO (down triangles), SOT (up triangles) and STT ($b=1/2$, circles)
drift, scaled by $v_1^2v_2/c^2$, versus $\alpha_c/\alpha_0$; dashed: leading order. (c)~NSO drift, scaled by $(1+\kappa_c)v_1^2v_2/c^2$, versus
$\Omega=\omega/\Gamma_v$, with $\Gamma_v=\bar\alpha\omega_{\rm ex}$, for $\psi=0$, without CD (open, solid line) and with $\alpha_c=\alpha_0/2$ (filled, dash-dotted).}
\label{fig:afm}
\end{figure*}

\emph{Antiferromagnet.}---Without the gyrotropic coupling, the N\'eel vector of a moving AFM wall does not tilt. Its dynamics follows a Lorentz-invariant sigma model in which
the magnon velocity $c$ plays the role of the speed of light~\cite{Kim2014,Tveten2014}, and the moving wall contracts as a
relativistic soliton, as observed for walls in a ferrimagnetic garnet~\cite{Caretta2020},
\begin{equation}
\Delta=\Delta_0\sqrt{1-v^2/c^2}.
\label{eq:lorentz}
\end{equation}
This holds for the planar N\'eel wall considered here, whose easy axis is perpendicular to the DMI vector; for an easy axis along
$\mathbf D$, the DMI couples the boost to an internal spiral and the width need not contract~\cite{LeeOtxoa2026}.
We describe the dissipation by the Rayleigh function of the two sublattices, with the interfacial CD acting identically on
both, as the DMI does. Both the Gilbert friction, $\alpha_0/\Delta$, and the CD, $\alpha_c\Delta_0/\Delta^2$, which scales once through the gradient
and once through the chirality, then grow as the wall contracts, and the projection of the chirality stays unity~\cite[Sec.~S13]{SM}. Neglecting the emission of magnon pairs, which adds friction only close to
$c$~\cite{TataraAkosaOtxoa2020}, the steady mobility is known exactly up to $v\to c$,
\begin{equation}
\gamma\Delta_0H=v\Big[\frac{\alpha_0}{\sqrt{1-v^2/c^2}}+\frac{\alpha_c}{1-v^2/c^2}\Big],
\label{eq:vexact}
\end{equation}
and its expansion gives $C_{\rm AFM}=-(1+\kappa_c)/2c^2$~\cite[Sec.~S14]{SM}, so that Eq.~\eqref{eq:drift} becomes
\begin{equation}
\langle v\rangle_{\rm AFM}=-\frac{3}{8}\,(1+\kappa_c)\,\frac{v_1^2v_2}{c^2}\cos\psi .
\label{eq:cafm}
\end{equation}
Without CD, Eq.~\eqref{eq:cafm} is the magnetic counterpart of the internal-mode ratchet of relativistic
kinks~\cite{MoralesMolina2003,MoralesMolina2006}, the Lorentz contraction playing the role of the internal mode; the factor
$1+\kappa_c$ is the contribution of CD. For weak drive and $\alpha_c>0$, the AFM drift is therefore directed against the strong
stroke, and, at fixed velocity amplitudes, the CD enlarges it instead of reversing it; at fixed field amplitudes, the lower mobility,
$v_n\propto1/\bar\alpha$, outweighs the factor $1+\kappa_c$. At finite frequency the drift acquires
the factor $\mathrm{Re}[e^{-i\psi}B(\Omega)]$, $B=(1+i\Omega)^{-2}(1-2i\Omega)^{-1}$, with $\Omega=\omega/\Gamma_v$, $\Gamma_v=\bar\alpha\omega_{\rm ex}$ the relaxation rate of the velocity and $\omega_{\rm ex}$ the exchange
frequency: it stays backward at all frequencies for $\psi=0$, appears only as $\Omega^3$ at $\psi=\pi/2$, and decays as $\Omega^{-3}$, faster
than the FM drift~\cite[Sec.~S16]{SM}. Under STT the Gilbert contribution of the contraction cancels exactly, at any frequency, and
\begin{equation}
\langle v\rangle_{\rm STT}=-\frac{3\kappa_c}{8}\,\frac{(1-b)^2}{b^2}\,\frac{v_1^2v_2}{c^2}\cos\psi:
\label{eq:stt}
\end{equation}
here too, the Gilbert part cancels and the STT drift probes CD directly. The damping-like SOT acts on the untilted wall at full
efficiency and, for weak drive, gives the NSO drift; at strong drive it tilts the domains, which widens the wall and can
reverse the drift~\cite[Sec.~S17]{SM}.

We test the AFM theory with simulations of the Landau--Lifshitz--Gilbert equations of both sublattices, with $\Delta_0=13.7$~nm,
$c=10.85$~km/s, $\alpha_0=0.005$ and the CD evaluated from each sublattice's own magnetization, in the regime where the theory is
controlled~\cite[Secs.~S18 and S19]{SM}. The staggered NSO field exists only in crystals with locally broken
inversion symmetry, in which the two sublattices are inversion partners, such as CuMnAs and Mn$_2$Au~\cite{Zelezny2014}; we include it for
completeness, as a drive that acts on the wall position alone. The interfacial CD, like the interfacial DMI, requires broken global inversion, as in
heavy-metal/antiferromagnet bilayers and synthetic antiferromagnets, where the damping-like SOT is the natural drive. The steady velocity follows Eq.~\eqref{eq:vexact} to within 0.3\% up to $v=0.7c$, and the width follows
Eq.~\eqref{eq:lorentz} to within 0.1\% up to $v=0.5c$, also at every instant of an oscillating drive [Fig.~\ref{fig:afm}(a)]. Under
the biharmonic NSO field with $v_1=0.1c$ the wall drifts backward at $-199.7$~cm/s, against $-198.5$~cm/s from the exact theory and
$-201.9$~cm/s from Eq.~\eqref{eq:drift}; the drift follows $\cos\psi$ and the cubic law from $v_1=0.05c$ to $0.3c$. At fixed velocity amplitudes, the CD enlarges it by
the factor 1.315 at $\alpha_c=\alpha_0/2$, against 1.318 from the theory, under NSO and SOT drive alike [Fig.~\ref{fig:afm}(b)]. Under STT
[Fig.~\ref{fig:afm}(b)] the drift is $-0.3$~cm/s without CD and $-69.0$~cm/s at $\alpha_c=\alpha_0/2$, vanishes for $\beta=\bar\alpha$ and grows as $(1-b)^2/b^2$ on both
sides~\cite[Sec.~S18]{SM}. From $\Omega=0.03$ to 3 the drift falls by two orders of magnitude and follows the theory to within
0.6\% of its quasi-static value [Fig.~\ref{fig:afm}(c)]. A second, soft and strongly damped parameter set confirms the finite-drive
theory: the domain tilt reverses the SOT drift near $c^2/v_K^2\simeq7.6$, with $v_K$ the drive scale at which the field reaches half
the anisotropy field~\cite[Secs.~S17 and S18]{SM}.

\emph{Discussion.}---The two ratchets share the sum rule~\eqref{eq:sumrule} and differ only in what makes the friction velocity dependent:
the tilt of the wall in one, its relativistic contraction in the other. This difference makes the drift
a two-way probe. In a ferromagnetic track with $\varepsilon>0$, a field drives the wall backward without CD and forward above the threshold~\eqref{eq:threshold},
so that the direction of the drift alone bounds $\alpha_c$, while comparing the two drives fixes
its value. In the simulations, $D$ and $\alpha_c$ are treated as independent parameters, which isolates the conservative and the
dissipative role of the chiral interaction; in a material both stem from the same relativistic spin--orbit physics, but
their magnitudes need not be correlated. Since the threshold is set by the anisotropies and depends only weakly on $D$,
the reversal requires only a large enough CD of the right sign: the CD must raise the damping of the wall chirality selected
by the DMI, $\alpha_c>0$; a negative $\alpha_c$ would add to the backward drift instead. In an antiferromagnet, the backward drift grows as $1+\kappa_c$ at fixed velocity amplitudes, and the STT drift gives $\kappa_c$ directly.
Other gradient-dependent damping that is even in the chirality, such as the nonlocal damping of conducting
ferromagnets~\cite{ZhangZhang2009,Yuan2014,Weindler2014}, would also break the STT cancellation. In a ferromagnet it can be separated
from CD by forcing the wall into the chirality opposite to that selected by the DMI with an in-plane field~\cite{Jue2016}, which
reverses the chiral contribution but not the even one. In a compensated antiferromagnet an in-plane field couples only quadratically to
the N\'eel vector and does not select the chirality, and inverting the stack reverses the DMI and the CD together, so that the CD of
the selected chirality keeps its sign; the two dampings can instead be told apart by their scaling with the wall width, $\alpha_c\propto1/\Delta_0$
for CD against $1/\Delta_0^2$ for nonlocal damping, or in ferrimagnets and synthetic antiferromagnets, whose net moment restores the
in-plane-field test. For $\alpha_c>0$ and field drive at low frequency, the CD contribution,
$\langle v\rangle(\alpha_c)-\langle v\rangle(0)$, is forward in a ferromagnet and, at fixed velocity amplitudes, backward in an antiferromagnet, so
that its sign tells the two orders apart. In ferrimagnets and synthetic antiferromagnets, the net spin density restores a tilt, and $C$ is the sum of a
tilt term, $\lambda/v_*^2$ with $v_*$ inversely proportional to the net spin density, and the contraction term, $-(1+\kappa_c)/2c^2$. Far from
angular-momentum compensation the tilt dominates, and close to it the contraction does: a ferrimagnet with sufficient CD
should show a reversal of the drift with temperature or composition near the compensation point, where ferrimagnetic walls
are fastest~\cite{KimNatMater2017,Caretta2018}; we discuss this case, and the assumptions of the theory, in Secs.~S20 and S21 of Ref.~\cite{SM}. Across compensation the rest width $\Delta_0$ also varies, through the sublattice exchange and
anisotropies~\cite{LendinezOtxoa2026}, which rescales the friction $\bar\alpha/\Delta_0$ together with $v_*$ and $c$.

The effect is large enough to be measured. For a film with $D=0.3$~mJ/m$^2$, $\alpha_0=0.02$ and $\alpha_c=0.25\,\alpha_0$, a
biharmonic field of 0.49 and 0.24~kA/m, below the Walker field of 1.25~kA/m, gives a drift of 7~cm/s at 10~MHz: over 10~$\mu$s
the wall advances by 0.7~$\mu$m, readily resolved by Kerr microscopy, and a bubble domain changes its diameter by twice that
amount. These fields lie below the depinning fields of sputtered ultrathin films, so the experiment calls for low-pinning
films, such as epitaxial garnets~\cite{Caretta2020}. In an antiferromagnet with $c=10$~km/s, velocity amplitudes $v_1=1$~km/s and
$v_2=0.5$~km/s and $\kappa_c=1/3$ give
$-250$~cm/s, at drive frequencies up to $\Gamma_v\sim10^{10}$--$10^{11}$~s$^{-1}$.

In summary, a moving chiral domain wall is an intrinsic ratchet: because its width and internal tilt change with velocity, and
chiral damping is tied to both, its friction depends on how fast it moves, and an unbiased drive with unequal strokes
displaces it without any patterned asymmetry. In a narrow ferromagnetic track, chiral damping overturns the backward drift of the breathing
wall once it exceeds a few percent of the Gilbert damping; in an antiferromagnet, it amplifies, at a given velocity, the drift of a
Lorentz-contracted wall; under spin-transfer torque, within the present damping model, no drift arises without it. A single, unbiased experiment thus
quantifies chiral dissipation and, through the sign of the drift, the magnetic order of the moving wall.

\begin{acknowledgments}
M.M. was supported by JSPS KAKENHI (Grants No.~JP24H02231 and No.~JP25H00611), JST CREST (Grant No.~JPMJCR20T1), and the Waseda University Grant for Special Research Projects (Grant No.~2026C-147).
\end{acknowledgments}

% ---- Supplemental Material appended page by page with graphicx ----
\clearpage
\onecolumngrid
\pdfximage{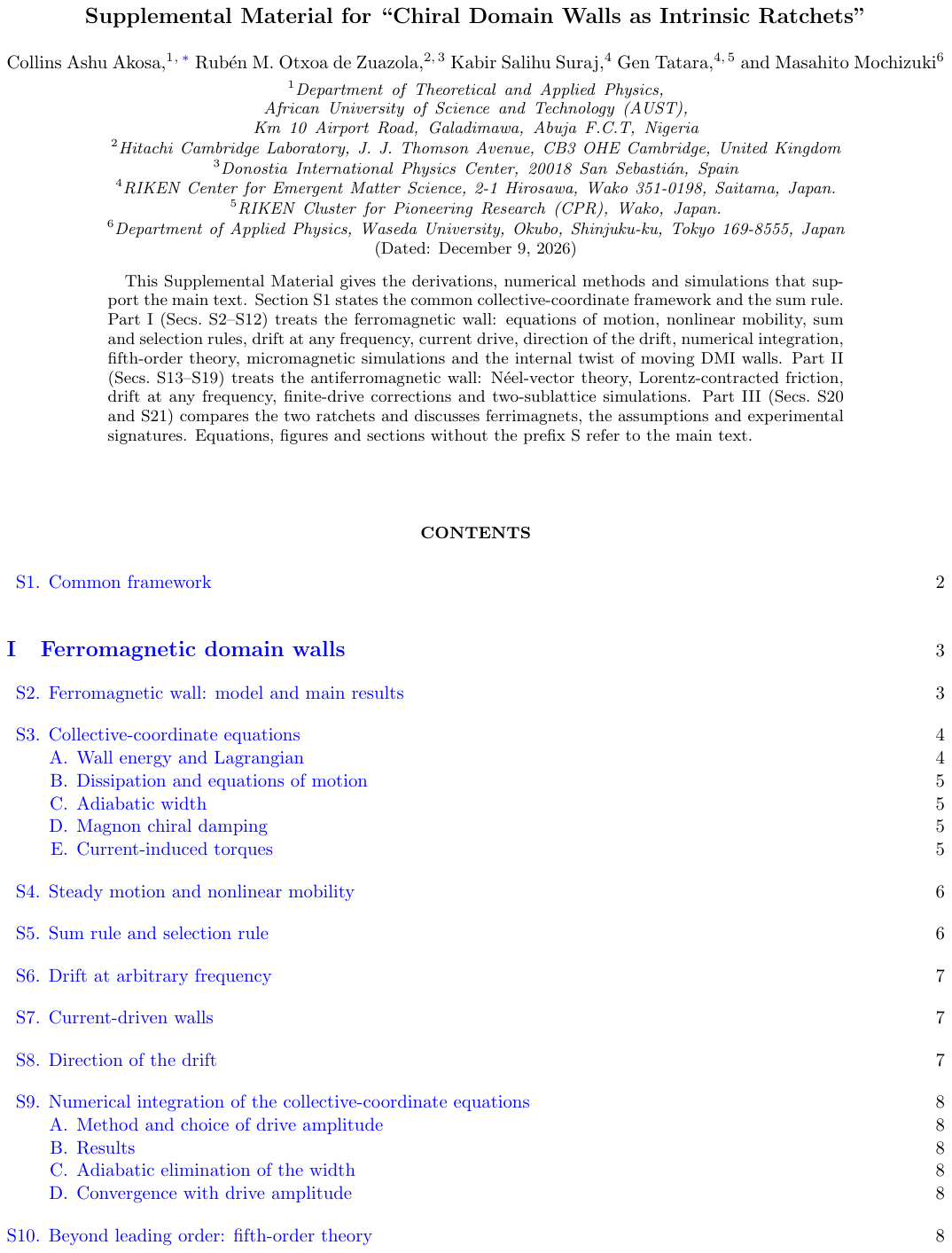}
\edef\SMpages{\the\pdflastximagepages}
\newcount\SMpage
\SMpage=1
\loop
  \thispagestyle{empty}%
  \noindent\makebox[\textwidth][c]{\includegraphics[page=\the\SMpage,height=0.97\textheight,width=\textwidth,keepaspectratio]{Supplementary_Material.pdf}}%
  \clearpage
  \advance\SMpage by 1
\ifnum\SMpage<\numexpr\SMpages+1\relax\repeat

\end{document}